\documentclass[10pt]{article}
\usepackage[letterpaper]{geometry}
\usepackage{hicss}
\usepackage{times}
\usepackage[none]{hyphenat}
\usepackage{url}
\usepackage{latexsym}
\usepackage{minted}
\usepackage{indentfirst}
\usepackage{graphicx}
\graphicspath{{images/}}
\usepackage[style=authoryear, backend=biber]{biblatex}
\usepackage{booktabs}
\usepackage{stfloats}
\usepackage{tabularx}
\title{From Bottleneck to Resolution: A Cross-Cultural Study of Behavioral Competency in Software Engineering Students}

\author{Bachan Ghimire \\
University of Victoria \\
{\underline{ bachan48@uvic.ca}} \\ \And
Fulvia Lima \\
Federal University of Pernambuco\\
{\underline{ffl2@cin.ufpe.br}} \\ \And
Aarjan Ghimire \\
University of Victoria \\
{\underline{aarjang@uvic.ca}} \\ \And
Daniela Damian\\
University of Victoria \\
{\underline{danielad@uvic.ca} }
}

\begin{document}
\maketitle

% ── abstract ───────────────────────────────────────────────────────
\begin{abstract}
Students in project-based software engineering programs often find non-technical
challenges such as coordination and teamwork harder than technical ones. We examined
how behavioral competencies contribute to resolving technical problems and how
site context shapes that process. Analyzing 46 problem-specific instances from
18 student developers in a community-engaged software engineering program across
Canada and Nepal, we identified three mechanisms associated with problem
resolution: guided troubleshooting, expectation alignment, and capability routing.
Abandoned features co-occurred with the absence of a response to a blocked problem.
In our cross-site analysis, three patterns on how behavioral competencies are
contextually enacted emerged. In Nepal help-seeking required overcoming
peer-judgment anxiety, while in Canada client communication required learning
unfamiliar professional norms, among other differences across sites. We contribute a
granular account of the mechanisms through which students resolve technical problems
and a cross-site comparison of behavioral competencies across culturally
and institutionally distinct sites of the same program.
\end{abstract}

\subsubsection*{Keywords:}

Behavioral Competencies, Software Engineering Education,
Community-engaged Learning, Cross-cultural Study

%--------------------------------------------------------------
\section{Introduction and Background}
%--------------------------------------------------------------
Software development is fundamentally
a socio-technical and a global activity. Producing
a working system requires not only technical execution but
continuous interpersonal judgment: negotiating requirements
with clients, coordinating a team under pressure, and asking
for help before a skill gap causes damage
\parencite{strode2022, munir2021}. These interpersonal and
self-regulatory capacities are \textit{behavioral
competencies}, distinct from technical skills in that they
are only observable when a person performs under realistic,
contextual conditions \parencite{westera2001, epstein2002}.

Community-engaged Software Engineering (SE) programs, in which
student teams work with real clients on community-driven problems, place these competencies under immediate demand
\parencite{davis2019, kurkovsky2023}. The authenticity of these settings makes them ideal for studying how behavioral competencies function under real pressure
\parencite{oran2023, kolb1984}.

Studies show that students in project-based SE courses
find behavioral challenges such as teamwork, client
communication, and coordination harder than technical
ones \parencite{nasir2025, li2023software, licorish2021}.
But this evidence was generated from analysis of project
level data, a level higher than problem-specific
instances. A more granular analysis allows us to provide evidence on what a student does in response to a blocked problem that suggests whether it resolves. We term
these responses \textit{behavioral actions}: any
interpersonal or self-regulatory move a student makes
when facing a technical problem. When a feature is abandoned, the usual explanation is technical, but a student who kept working alone without asking for help, escalating, or renegotiating scope produces the same visible output as one who simply did not know how. This is particularly true of students who are technically proficient but fear peer judgment or stay silent in a client meeting because they lack a practiced script for it \parencite{kuperwajs2023}. Programs that assess only technical output cannot distinguish the two. What is needed is not just knowing which action was taken, but understanding the process through which a behavioral action moves a blocked problem toward
resolution. We term this process a \textit{behavioral
mechanism}. Understanding these mechanisms can inform a program whether to teach a missing skill or create the conditions under which a student will use one they already have. We use the three terms consistently and distinctly throughout. A \textit{behavioral action} is an observable move a student reports making; it is what we code. A \textit{behavioral mechanism} is the process by which such an action changes the state of a blocked problem; it is what we infer across episodes. A \textit{behavioral competency} is the capacity, and the enabling conditions, a student needs in order to perform the action; we do not measure it directly and treat it throughout as inferred from reported action rather than demonstrated.

Knowing what resolves problems is necessary but not sufficient. Graduates enter teams distributed across countries and cultures, and the competencies required of them, how to communicate across hierarchies and navigate institutional norms, are shaped as much by context as by the technical work itself \parencite{christensen2022, smite2021}. Yet SE education research remains concentrated in Western and high-income contexts \parencite{fazli2017}, so the programs it informs are being implemented in non-Western settings without evidence that the behavioral competencies they teach match what those settings require. Whether enacting the mechanisms that resolve project problems requires structurally different competencies across culturally distinct sites of the same program has not been examined. If it does, a uniform curriculum will fit one context well and the other poorly.

This paper addresses both gaps through a qualitative analysis of student developers in a community-engaged STEM program at University of Victoria (UVic), operating simultaneously in Canada and Nepal. Drawing on semi-structured interviews analyzed through a granular lens, we pursue two questions:

\begin{description}
    \item[\textbf{RQ1:}] What behavioral mechanisms enable problem resolutions in student software engineering projects?
    \item[\textbf{RQ2:}] How do behavioral competencies in students differ across Nepal and Canada?
\end{description}

RQ1 identifies the behavioral mechanisms associated with the resolution of technical problems. Without that foundation, there is no basis for asking whether cultural context changes the enactment of those mechanisms. RQ2 then examines how that differs between Canada and Nepal. The primary contributions of this study are: (1) a granular account of the mechanisms through which students described behavioral actions moving project problems toward resolution; (2) a comparison of behavioral competency across culturally and institutionally distinct sites of the same SE program.

%--------------------------------------------------------------
\section{Related Work}
\label{relwork}
%--------------------------------------------------------------
\subsection{Theoretical Background}
%--------------------------------------------------------------
\textit{Self-determination theory} holds that sustained motivation depends on three basic psychological needs: competence, relatedness, and autonomy \parencite{ryan2020}. A skill gap a student cannot bridge alone threatens competence, as does an
unfamiliar professional setting; fear of peer judgment threatens relatedness. Identifying which need is under threat is what distinguishes teaching a skill from changing the conditions that allow a student to use one they already have.

\textit{Scaffolding theory} treats instructional support as
contingent: structured to reduce the cognitive and social
cost of a target behavior, and designed to fade as learners
develop competence and autonomy \parencite{belland2016}.
This framing applies to behavioral actions as much as
technical ones. Deliberately building a student's capacity
to ask for help or renegotiate scope requires the same
intentional support as teaching a coding skill, and the
program studied here progressively reduces direct mentoring
as teams develop that capacity.

\subsection{Help-Seeking and Communication}

\textcite{hussein2021} found that conflicts in priorities and task uncertainty drove most collaboration failures in project-based learning, and that teams applying structured communication and planning recovered from them, without examining what resolved technical problems within individual events. \textcite{oconnell2023} move closer to that level, finding that organizing student accounts into narrative segments around key challenges surfaced distinct regulatory behaviors, including goal-setting and supervisor interaction, that differentiated higher-performing groups. Help-seeking is most directly implicated in problem resolution, yet \textcite{kuperwajs2023} found that programming students weigh fear of peer judgment, competitive norms, and question type when deciding whether to ask for help, so students who recognize a skill gap do not automatically act on it. Whether that gap between recognizing a problem and acting on it is associated with resolution outcomes within individual project events has not been examined.

\subsection{Behavioral Competencies in Teams}

Students consistently find teamwork, client communication, and coordination harder than technical components. \textcite{licorish2021} show that communication practices and team planning are structural determinants of software quality in student projects, independent of technical skill level. \textcite{matturro2019} identify communication as the most frequently cited soft skill in the SE literature, followed by teamwork and analytical thinking, and \textcite{barr2024} found communication and interpersonal competencies the most frequently evidenced categories in portfolio evidence from work-based SE apprentices. Despite this convergent picture, the mechanisms through which behavioral actions contribute to the resolution of specific project problems have not been examined at a granular level.

\subsection{Community-Engaged and Cross-Cultural SE Education}

Community-engaged software engineering provides a distinctive
context for behavioral competency development because the
interpersonal competencies are genuine and cannot be scripted in
advance. \textcite{davis2019} describe a multi-semester model in which communication with non-technical clients proved as important as technical delivery, \textcite{kurkovsky2023} documents the challenges that arise when community partners lack technical expertise, and \textcite{oran2023} find that real clients with genuine deadlines produced deeper integration of technical and behavioral skills than simulated exercises. However, these studies do not examine how behavioral competencies vary across culturally distinct implementations of the same program, despite evidence that context shapes which behavioral actions a setting requires: hierarchical organizational cultures create communication barriers that less hierarchical settings do not face \parencite{smite2021}, and cultural background shapes how students seek help, surface disagreement, and engage with authority in engineering teams \parencite{jiang2023}.

%--------------------------------------------------------------
\section{Methodology}
%--------------------------------------------------------------
This study employs a qualitative design
with semi-structured interviews as the primary data source, collected from students in INSPIRE UVic: a community-engaged software engineering program at UVic. INSPIRE is a four-month, annually recurring experiential learning initiative in which diverse student
teams work with non-profit partners to develop
software solutions for social or environmental challenges.
The program provides students in STEM degrees with a curriculum in the form of trainings, lectures, and workshops in professional
conduct, client communication, design thinking methodologies, equity, and inclusion, alongside technical workshops in web
development, version control, and Agile practices. Students are mentored by industry professionals who progressively reduce direct involvement as teams develop
competence and autonomy, consistent with scaffolding
theory \parencite{belland2016}. Our study follows established practices for socio-technical research
in software engineering
education~\parencite{yin2018, oconnell2023}.

Following its establishment in 2022, INSPIRE UVic expanded to Nepal with identical structures and
centrally administered curriculum at both sites.
We selected the 2023 cohort projects for this study as it predates the widespread adoption of generative AI tools in
student development workflows, providing a baseline
of behavioral competency factors under conditions where students were unlikely to delegate technical problem-solving to AI assistance. The 2023 projects covered community transformation indicators and blood donation management in Nepal, and Indigenous language revitalization, wildfire and security monitoring, and sustainable water management in Canada.

\begin{table*}[!b]
\caption{Coding Categories, Definitions, and Codes}
\label{tab:codebook}
\begin{tabularx} {\textwidth}{p{2.2 cm}Xp{4.8cm}}
\toprule
\textbf{Category} & \textbf{Definition} & \textbf{Codes} \\
\midrule
Technical Bottleneck (TB) &
The technical obstacle blocking progress. Episodes with no technical bottleneck are coded on BA and OC only. &
\textit{Unfamiliar Technology or Tooling, Implementation or Debugging Failure, Requirements or Scope Uncertainty, Specialized Knowledge or Skill Gap} \\
\addlinespace
Behavioral Action (BA) &
Any interpersonal or self-regulatory move made in response to a blocked problem rather than continuing alone: reaching outward, or self-directed learning. Persisting alone is coded as No Behavioral Action. &
\textit{Self-Directed Learning, Help-Seeking and Consultation, Stakeholder and Professional Communication, Team Coordination and Self-Regulation, No Behavioral Action} \\
\addlinespace
Outcome (OC) &
Whether the problem was overcome by the end of the participant's account. \textit{Resolved}: the task or feature was completed and working. \textit{Unresolved}: all other outcomes. &
\textit{Resolved, Unresolved} \\
\bottomrule
\multicolumn{3}{l}{
\footnotesize Code definitions and
the full episode coding matrix with quotes are available in the
replication package at
\textit{https://tinyurl.com/ghimire-competency}}
\end{tabularx}
\end{table*}

\subsection{Participants}

In our study, eighteen student developers participated across both sites. The Nepal cohort comprised eight participants (NP-P1 through NP-P8) from two teams and the Canada cohort comprised ten participants (CA-P1 through CA-P10) from three teams. Sampling was purposive: all students who completed the program period and provided consent were invited. All 18 eligible students participated, so the sample is the full eligible population rather than a subset of it. Participants were primarily undergraduates in their second through fourth year with limited prior team software project experience, making the program a primary site of behavioral competency development for most. Team diversity in skill level (year in their studies) and background (study major) was a deliberate program design feature. All identifying details have been removed and the study was approved by the University Ethics Board.

\subsection{Data Collection}
\label{collection}
Semi-structured interviews were conducted near the end of the 2023 program, were audio-recorded, and transcribed verbatim. Because challenges occur unpredictably over a four-month period, continuous observation was logistically impossible and interviews were the most reliable way to capture behavioral and cognitive barriers. Questions asked participants to describe specific project challenges, the actions they took in response, and whether the challenge resolved. Structured probing asked about the circumstances under which each challenge arose and what happened as a result. A parallel set of questions explored situations where challenges were not resolved and what prevented resolution. Each interview ran approximately 45 minutes and was conducted in English at both sites, so no translation step intervened between what participants said and what was coded. Interviews were conducted by an author who holds no role in the program, and the independent coding reported below was carried out by a second author also outside the program. The remaining authors are involved in delivering the program. Assigning both data collection and independent coding to the two non-program authors was intended to limit the social-desirability pressure that reporting to program staff would create, though it cannot remove it: participants knew the study originated with the program.

\subsection{Data Analysis}
\label{sec:analysis}

We segmented the transcripts into problem-specific
narratives where students describe a technical challenge they
encountered and the steps they took in response. We
define each of these narratives as a
\textit{problem-episode}: a segment in interview transcript with a clear start and end, structured and coded in three categories: \emph{Technical
Bottleneck}, where a technical challenge was found, \emph{Behavioral Actions}, whether an action was
taken in response to the challenge, and
\emph{Outcome}, a resolution or non-resolution of the problem, defined in Table~\ref{tab:codebook}. This unit of analysis allows behavioral actions to be linked to outcomes within an isolated event rather than across an entire project. 

For example, a Canadian team was
developing a video-based object recognition system that
crashed repeatedly with no obvious cause:
\begin{small}
\textit{``I don't know how to debug the code using
the professional debugging tool that comes with the
browser..we had an issue where it will crash after
sitting there for five minutes. We reached out to our
mentor, and she guided us on how to use the debugging
tool. We were finally able to find where the exact point
the website crashes.''}
\end{small}
Each coding category maps directly onto this account.
The TB was the website crash with no
identifiable cause. The BA was the student
escalating to the mentor rather than continuing alone.
The OC was resolution: the mentor demonstrated the
debugging tool and the fault was fixed.

A total of 24 episodes were identified in the Nepal data
and 22 in the Canada data ($N = 46$). Codes within the three categories were developed through iterative coding and consolidated into their respective grouped codes. Grouped BA codes are shown in Table~\ref{tab:codebook}.
Inter-coder agreement was established on a random sample of 12 episodes, 6 from each site, coded independently across the three categories, achieving $\kappa \geq 0.84$ after two rounds of discussion. 

The 46 episodes are nested within 18 participants and five teams and are not independent observations. Each episode is drawn from a single participant's account and accounts were not merged, so episodes from the same team may describe one underlying event from more than one perspective.

Each episode carries exactly one behavioral action code, that of the action the participant linked to the episode's outcome. Where an account described independent effort followed by an outward-reaching action, the episode is coded on the latter; where an account described separate problems, it was segmented into separate episodes. The coding therefore does not represent action sequences within an episode, and a resolved episode coded Help-Seeking may have been preceded by unsuccessful self-directed effort. Rates should be read as rates for the action that closed an episode, not for the only action a student took. Outcome is coded as a binary because the analysis concerns which episodes reached full resolution; Unresolved groups partial progress, abandonment, rework and deferral without distinguishing among them. For the cross-site comparison, the distribution of behavioral action codes was compared between Nepal and Canada to identify descriptive differences in how students responded to project challenges at each site.

Mechanism derivation proceeded in three steps, all after coding was complete. We grouped the 33 episodes containing a technical bottleneck by BA code and, for each resolved episode in a group, wrote a one-line statement of what the account said had changed about the problem between the action and the outcome. Statements describing the same change of state were then grouped, which produced three candidate mechanisms. Each candidate was tested against the unresolved episodes in the same BA groups, with an unresolved episode that matched the candidate's description treated as disconfirming. The analysis was abductive rather than inductive or deductive: coding of bottleneck, action and outcome was inductive and theory-free, and self-determination theory and scaffolding theory entered only afterwards, in interpreting why the mechanisms might work. Neither theory was used to generate the codes or the mechanisms. Competencies were not coded at any point; they are inferred from reported actions in Section~\ref{sec:rq2} and are bounded accordingly.
% --------------------------------------------------------------

%--------------------------------------------------------------
\section{Findings}
%--------------------------------------------------------------
This section reports findings from 46 problem episodes: 24 from Nepal and 22 from Canada, of which 24 resolved. Table~\ref{tab:distribution} shows the distribution of BA codes and outcomes across both sites. Each episode was assigned exactly one behavioral action code; for six episodes that code was No Behavioral Action, and none of those six resolved. Among the 40 episodes assigned a behavioral action, resolution varied by action type, from 10 of 12 for Help-Seeking and Consultation to 4 of 10 for Self-Directed Learning. 13 of the 46 episodes had no TB. The
challenge in these episodes was interpersonal from
the outset: a team communication failure, a confidence
barrier, or a stakeholder relationship requiring
navigation. Of the 33 episodes that did involve a technical problem, {\textit{Unfamiliar Technology or Tooling} was the most common (9 episodes); the other three bottleneck types accounted for 8 episodes each, reflecting the socio-technical complexities of SE.

\begin{table}[!h]
\caption{Episode Distribution by BA Codes}
\label{tab:distribution}
\centering\small
\begin{tabularx}{\columnwidth}{>{\raggedright\arraybackslash}Xrrrrc}
\toprule
\textbf{BA Code} & \textbf{NP} & \textbf{CA} &
\textbf{Total} & \textbf{Res.} & \textbf{Rate} \\
\midrule
Self-Directed Learning & 6 & 4 & 10 & 4 & 40\% \\
\midrule
Help-Seeking \& Consultation & 5 & 7 & 12 & 10 & 83\% \\
\midrule
Stakeholder Communication & 4 & 6 & 10 & 7 & 70\% \\
\midrule
Team Coordination & 6 & 2 & 8 & 3 & 38\% \\
\midrule
No Action & 3 & 3 & 6 & 0 & \ 0\% \\
\midrule
\textbf{Total} & \textbf{24} & \textbf{22} &
\textbf{46} & \textbf{24} & \textbf{52\%} \\
\bottomrule
\end{tabularx}
\end{table}

\subsection{RQ1: Mechanisms of Problem Resolution}

Table~\ref{tab:distribution} shows that outcomes varied across BA types. Episodes were distinguished less by whether an action was taken than by which type of action participants described. Through a thematic analysis across the episodes, three \textbf{behavioral mechanisms} were developed that describe distinct processes through which participants described BAs moving TBs toward resolution. The mechanisms are derived from the 33 episodes containing a TB; the remaining 13 episodes are retained in Table~\ref{tab:distribution} to show that similar behavioral action patterns appear in episodes without a technical bottleneck.

\subsubsection{Mechanism 1: Guided Troubleshooting.}

In these episodes, when a student asked a teammate, mentor, or external expert, that person identified the exact nature of the problem, converting an undefined blockage into a locatable, fixable issue. Participants described needing not to develop a new skill but to reach someone with existing knowledge who could point to what was wrong. This mechanism is primarily drawn through \textit{Help-Seeking and Consultation} and secondarily through \textit{Team Coordination}. NP-P6 illustrates the pattern: \textit {"I tried to
do it by myself...it took me almost two days. One of my team
members helped me, and I could overcome that part easily."} The quote captures the pattern across multiple episodes: extended solo effort followed by a brief, targeted conversation that resolved what days of independent work had not. The gap appeared to be not the skill itself but
access to someone who could locate the problem.

\subsubsection{Mechanism 2: Expectation Alignment.}

In these episodes, when a student communicated with a community partner or client, they corrected a false assumption about what the project was supposed to deliver, and work that had been technically competent but misdirected was redirected toward the actual need. This mechanism is drawn through the BA \textit{Stakeholder and Professional Communication}. Every episode in which this BA code met a technical bottleneck resolved and 7 of 10 resolved across the corpus. Most of these episodes involved requirements engineering challenges rather than a development challenge. NP-P2 describes the shift: \textit{"most of our project was based on
assumptions...after meeting with the hospital administrator,
we made some things correct, he gave us information we
could actually relate to."} The mechanism is a change in direction rather than execution. Teams that stayed within their assumptions kept building competently toward the wrong target, and a single stakeholder conversation changed what was being built rather than how it was being built.

\subsubsection{Mechanism 3: Capability Routing.}

When a team redistributed a task to the member with the relevant skill, the technical gap was bypassed rather than filled. As described, the mechanism involved interpersonal trust and explicit role negotiation:} the student with the gap had to
accept relinquishing the task; the student with the skill had
to accept taking it on. This mechanism is drawn from episodes containing \textit{Team Coordination} and \textit{Help-Seeking \& Consultation} actions on specialized-knowledge bottlenecks. All such episodes are Canadian, and most resolved. CA-P4 illustrates: \textit{"I did the math calculations to figure out pipe types and pump sizing. [Teammate] did the research on specifics. Communicating what we knew and trusting that person to do it right was a challenge...you have to have faith in your partner."}. In these accounts, resolution did not involve anyone acquiring a new technical skill. It involved the team identifying who already had the relevant one and reorganizing around that. The behavioral work was not learning; it was coordinating.

\subsubsection{Patterns in Non-Resolved Episodes.}

The pattern most consistently present across non-resolved episodes was \emph{passive persistence} without escalation: students continued working alone on problems beyond their knowledge
boundary rather than invoking help-seeking, scope
renegotiation, or expert consultation. In 6 episodes, no
new approach was tried at all. CA-P3 describes a backend
feature left permanently unfinished: \textit{"We had very little experience coding backend and also
databases..a span of a month trying to figure it
out...we just left it on the back burner and it never
got done this term."}
In this account, the barrier described was not understanding the gap but acting on it. In 6 further episodes, students tried \textit{Self-Directed Learning} but the gap exceeded what could be learned within the project timeline. In these accounts, abandoned features were described as following not from technical difficulty alone but from the non-invocation of a behavioral action on a gap the student had already identified.
% Teaching the skill alone may not have addressed what
% the accounts suggest was missing.

% -------------------------------------------------------
\subsection{RQ2: Behavioral Competency Across Sites}
\label{sec:rq2}

{What differed by site was the competency required to enact each behavioral mechanism, and what stood in the way.
Nepal episodes more frequently
involved the BA \textit{Team Coordination}, Canada episodes \textit{Help-Seeking and
Consultation} and \textit{Stakeholder Communication}. At the mechanism level the
corpus is less symmetric: Guided Troubleshooting and Expectation Alignment appear at
both sites, while no Nepali episode records a completed Capability Routing. The sites
differ in project domain, partner structure, team composition, and institutional
setting as well as culture, and these factors co-vary, so we report at the site level
and treat culture as one candidate explanation among several. \textbf{Three
cross-site patterns} show how.

\subsubsection{Pattern 1: The competency required to act differed by site.}

At both sites, students described a site-specific competency they had to enact before the mechanism could be invoked, and the barrier was structurally different at each site.

In Nepal, three participants described peer-judgment anxiety as the inhibiting condition, fearing that teammates would dismiss their contributions, which appears to have silenced them before any action was taken. The barrier sat within the team, suppressing \textit{Help-seeking}, the action type with the highest resolution rate in the dataset. NP-P2 names it directly: \textit{"I could not say, in
the fear of what if they didn't listen me."} In the Nepali episodes, team-initiated encouragement was described as enabling students who could not self-initiate. This is Guided Troubleshooting with an inhibitory social layer that had to be removed first.

In Canada, the barrier emerged in professional settings rather than within the team. Students comfortable with peer communication struggled when addressing clients, partners, or public audiences; the inhibition was unfamiliarity with professional interaction norms rather than fear of judgment within the team. As CA-P4 explained, \textit{"I had just never really interacted with people in that professional setting...if I want a meeting, I should tell them exactly what time, and then it's more likely to happen."} Participants described resolution as coming through repeated exposure and explicit professional communication development. In these accounts, students who had not developed it did not reach the client conversations Expectation Alignment involves.

\subsubsection{Pattern 2: Stakeholder engagement requires
structurally different competencies.}

Both sites required students to align expectations with
community partners through BA \textit{Stakeholder Communication}.
The competency it required, however, differed structurally between sites.

Nepal's institutional context placed students inside
hierarchically complex, multi-sector partnerships. During a single field visit, one team navigated a hospital administrator, medical director, mayor, Red Cross representatives, and community donors, each requiring a different register and framing for the same project. The required competency was audience-adaptive delivery: calibrating the pitch in real time to institutional role. NP-P1 describes the challenge:
\textit{"the approach with the administrative director had to
be different from the medical director, the mayor, the Red
Cross...managing expectations was the problem."} No equivalent multi-stakeholder episode appeared in the Canadian data. Each episode here was an instance of the Expectation Alignment mechanism.

Canadian teams instead had to translate technical work for non-technical clients and, in some cases, bridge cultural distance before alignment was possible. In one episode a student drew on their cross-cultural background to lead a conversation with a First Nations Cultural Council, where cultural fluency rather than technical knowledge was the prerequisite. CA-P3 describes the approach: \textit{"I took
the lead on talking because I was there with a bunch of
white people who hadn't had to deal with that before...a lot of patience, a lot of listening."} The Expectation Alignment mechanism was the same as in Nepal; what Canada required to perform it was bridging cultural and professional gaps rather than adjusting to institutional hierarchy, and in this episode the conversation did not proceed until that bridging had occurred.

\subsubsection{Pattern 3: Internal coordination requires
different contextual preconditions.}

Both sites required internal \textit{Team Coordination} as a BA, but the
competency required to enact capability routing differed by site. In Nepal, three episodes document repeated sprint
over-commitment, surfaced each time by a structured end-of-sprint retrospective.
All three are coded unresolved: the team named the mismatch collectively but no one
moved the task. NP-P8 identifies the pattern: \textit{"we would
overestimate ourselves and not negotiate the task...when
we didn't finish, it felt like we could have negotiated
earlier."} What Nepal's context required was the willingness to declare an
individual shortfall. The retrospective supplied a collective substitute, letting the
team name the over-commitment without anyone saying they could not finish, and the
task stayed where it was.

In the Canadian episodes, no such step was needed. Canada's heterogeneous
project domains made skill boundaries visible, and teams described redistributing
tasks through direct negotiation rather than formal reflection. What the context
required was interpersonal trust: the willingness to relinquish a task and rely on a
teammate to handle it. CA-P4 explains this directly:
\textit{"communicating what we knew and trusting that
person to do it right was a challenge\ldots you have to
have faith in your partner."} The episodes that resolved through this pattern were all on specialized-knowledge bottlenecks, and none needed a collective step. Both competencies gate the same Capability Routing mechanism but carry a different cost: admitting
a personal limit in Nepal, ceding control of a task in Canada.

\subsubsection{Synthesis of Cross-site Behavioral Competencies.}

Where the mechanisms were the same, what differed was which competency the site
context required to enact each one. In Nepal, help-seeking required overcoming
peer-judgment anxiety, stakeholder work required audience adaptation across
institutional roles, and task redistribution required declaring an individual
shortfall. In Canada, the corresponding requirements were professional interaction
norms, cultural and disciplinary bridging, and interpersonal trust. Read across the
three patterns, the Nepali competencies largely concern what speaking costs a student
inside relationships they already occupy, while the Canadian ones concern acting in a
role the student had not occupied before.

\section{Discussion}
\subsection{From Bottleneck to Resolution}

A technical bottleneck is not the endpoint of a
problem; it is where a decision to act becomes
necessary. Across the episodes the three mechanisms describe, no resolved account gave acquiring a new skill as the means of resolution; participants described a behavioral action as the turning point.

Self-directed learning sits between passive persistence
and outreach. Episodes in which students attempted it resolved more often than those with no action, and it did not lead to resolution once the problem exceeded the student's existing knowledge boundary.
Six of ten went unresolved. SDL is autonomy in practice, and SDT holds that autonomy works well only when competence and relatedness are also met \parencite{ryan2020}. At the knowledge boundary, competence is precisely what is under threat. Without a mechanism to address that threat, autonomy is more likely to appear as passive persistence than as productive self-direction. Programs that scaffold independence as the default
response may be reinforcing the pattern observed in
non-resolved episodes.

In SDT terms, each of the three mechanisms addresses a need that is under threat at the point of blockage. Guided troubleshooting addresses competence by converting a vague problem into a locatable one. Expectation alignment redirects technically competent work toward the actual need; without a client conversation, a student can
build precisely and still build the wrong thing.
Capability routing places the task
where competence already exists.
Scaffolding theory frames the same point from a
different angle: the mechanisms may work by reducing the cost of the behavioral step needed at that moment
\parencite{belland2016}. Autonomy scaffolded on top of these mechanisms may become a strength; in these accounts, autonomy without them tended toward passive persistence.

The three mechanisms are not new labels for help-seeking, stakeholder communication and task redistribution, which are already well documented. What the episode-level view adds is that the same action carries a different mechanism, and a different outcome, depending on the bottleneck it meets. Help-seeking on an unfamiliar tool or a debugging failure resolved every episode in which it appeared, because what the student lacked was a locator rather than a skill. On a specialized-knowledge bottleneck the same outreach resolved most but not all, because there the action had to route the task to someone else rather than return it to the asker. Prior work reports these as one practice with one aggregate success rate; naming the mechanisms identifies the conditions under which invoking the practice coincides with resolution.

Guided troubleshooting and expectation alignment appeared at both sites, suggesting they are not specific to a single setting, though two sites of one program cannot establish generality. Capability routing appeared only in Canada, and with just one Nepali specialized-knowledge episode in the corpus we cannot separate a site-specific mechanism from an unobserved one. What differed by site was the competency each mechanism required and what inhibited it.

\subsection{What Site Context Shapes in Behavioral Competency}

For the mechanisms present at both sites, what differed was not the mechanism but what invoking it appeared to cost, and what conditions made invoking it possible. Participants in Nepal attributed their silence to peer-judgment anxiety. Participants in Canada attributed theirs to unfamiliarity with professional settings. Voice suppression is commonly attributed to hierarchical cultures {\parencite{smite2021, jiang2023}, and Nepal's pattern fits that. But a student
who cannot address a client because they have never
operated in a professional context is equally silent. What appeared to distinguish the accounts of students who spoke from those who did not was less their cultural background than whether they had a practiced script for that specific interaction.

Self-determination theory clarifies this distinction \parencite{ryan2020}. The cost of speaking was social in the Nepali accounts and practical in the Canadian ones. SDT calls these a relatedness threat and a competence threat respectively, and its value here is making that difference visible. SDT functions here less as a motivational model than as a diagnostic one. A program that cannot tell one from the other risks applying the wrong remedy to both.

The Nepali coordination episodes raise a question about what Agile retrospection does across contexts. Structured retrospection appears to have given the team a way to surface over-commitment collectively without naming an individual, and saying the team over-committed is less exposing than admitting a personal inability to finish a task. None of those episodes resolved, however, so in this corpus retrospection surfaced the mismatch without redistributing the work. Whether it is a precondition for redistribution or a substitute for it cannot be settled here.

Of the three patterns, stakeholder engagement is the most exposed to this co-variation; Patterns 1 and 3 are more plausibly cultural given their intra-team character. Both sites engaged non-profit, non-technical partners under strict deadlines, holding socio-technical pressure constant. Disentangling the two remains a priority for future work.

% %--------------------------------------------------------------
\subsection{Pedagogical Implications}
%--------------------------------------------------------------
The findings converge on two connected observations. Whether a project bottleneck resolved was associated with the type of behavioral action taken. What invoking that action appeared to cost, and what stood in the way, was associated with the cultural and institutional context of the site. Together,
these carry three implications for community-engaged SE
program design:

\textbf{
Scaffold outward-reaching behavioral actions, not
independence --}
The resolution rates in Table~\ref{tab:distribution} are descriptive counts, but they point away from scaffolding independence as the default response to student confusion.
The goal is not communication training in the abstract.
It is making the outward-reaching actions, asking a mentor,
consulting an expert, initiating a client conversation,
feel expected and low-cost at the moment a student is
stuck \parencite{belland2016}. Programs that assess only technical output miss the behavioral non-invocation that may lie behind the gap in the first place.

\textbf{Diagnose the inhibitory patterns before designing programs --}
RQ2 describes two inhibitory patterns that look alike on the surface. In the Nepali accounts the barrier sat inside the team; in the Canadian ones it emerged in professional-facing contexts. A single confidence-building intervention applied at both sites would address one and miss the other, which suggests programs should first identify which social boundary feels costly to cross at that specific site \parencite{ryan2020}.

\textbf{Use non-resolution accounts as site-specific
diagnostic data --}
An abandoned feature leaves no trace
in the codebase, invisible to every assessment instrument
that measures what was built. Programs could surface the
behavioral cause by requiring students to document blocked
episodes: the bottleneck, the action considered but not
taken, and why. In our data such blocks clustered around internal help-seeking in Nepal and professional-facing communication in Canada, so these records could ground the site-specific diagnosis rather than leaving it assumed, and connect assessment to the behavioral mechanisms associated with resolution.

%--------------------------------------------------------------
\subsection{Limitations and Threats}
%--------------------------------------------------------------

First, all evidence is retrospective self-report. Episodes were reconstructed by participants at the end of a four-month program and were not triangulated against repositories, issue trackers, or communication logs, so what we report is what students recalled and chose to describe. Second, the 46 episodes are nested within 18 participants and five teams and are not independent, so the rate in Tables~\ref{tab:distribution} 
are descriptive summaries of this corpus and support no inference to a population. Third, site is confounded with project domain, partner structure, team composition and program implementation, so a site difference cannot be attributed to national culture. Lastly, one program at two sites cannot establish generality; we claim analytic rather than statistical generalization to project-based SE programs of comparable structure.

We attempted to mitigate these threats by anchoring accounts to discrete episodes rather
than global self-assessment, by retaining unresolved and no-action episodes, and by
holding program structure and curriculum constant across both sites. Construct validity was supported by independent coding by an author outside the program context, reaching $\kappa \geq 0.84$ over two rounds on a sample of 12 episodes. Table~\ref{tab:codebook} gives coding categories rather than full definitions for reasons of space; the full codebook and the episode coding matrix are in the replication package.

%--------------------------------------------------------------
\section{Conclusion and Future Work}
%--------------------------------------------------------------
In these accounts, feature abandonment was associated not with technical difficulty alone but with the non-invocation of a behavioral action on a gap the student had already identified, a pattern visible only at the problem-specific level. Three mechanisms were associated with resolution: guided troubleshooting and expectation alignment at both sites, capability routing in the Canadian episodes only. Site context appeared to shape which competency each site required and what stood in the way. The contributions are a granular account of these mechanisms and of the non-invocation linked to abandonment, and a cross-site comparison of behavioral competencies under a consistent analytic framework.

Because the 2023 cohort predates widespread generative AI use, whether AI-assisted development suppresses these behavioral competencies or shifts which ones matter is an open question}. Additionally, longitudinal studies are needed to track how these competencies evolve as students transition into a global, AI-augmented software industry.

\printbibliography
\end{document}